\documentclass[11pt,a4paper]{article}

\usepackage[a4paper,margin=1in]{geometry}
\usepackage{amsmath,amssymb,amsthm}
\usepackage{booktabs}
\usepackage{enumitem}
\usepackage{tikz}
\usetikzlibrary{calc,patterns,decorations.pathreplacing,arrows.meta}
\usepackage{hyperref}
\hypersetup{colorlinks=true,linkcolor=blue!50!black,citecolor=blue!50!black,urlcolor=blue!50!black}

\theoremstyle{plain}
\newtheorem{theorem}{Theorem}
\newtheorem{corollary}[theorem]{Corollary}
\newtheorem{lemma}[theorem]{Lemma}
\theoremstyle{remark}

\setlist[enumerate]{leftmargin=*,itemsep=1pt,topsep=2pt}
\renewcommand{\epsilon}{\varepsilon}
\newcommand{\eps}{\varepsilon}
\DeclareMathOperator{\OPT}{OPT}
\DeclareMathOperator{\units}{units}
\DeclareMathOperator{\off}{off}
\DeclareMathOperator{\ext}{ext}

\definecolor{sA}{HTML}{C9DAEC}   % single, light
\definecolor{sB}{HTML}{9DBEDD}   % single, darker
\definecolor{tr}{HTML}{F6D492}   % triple
\definecolor{ex}{HTML}{8B4A0F}   % extra time unit of a triple
\definecolor{xr}{HTML}{C8102E}   % the new job x
\definecolor{bg}{HTML}{C5C8D2}   % big job
\definecolor{nd}{HTML}{E6E7EC}   % machine box in Figure 2
\definecolor{blu}{HTML}{2763A8}  % arrows for singles

\def\cw{0.5}\def\ch{0.42}\def\sw{0.09}
\newcommand{\piece}[3]{% type, label, y
  \ifcase#1\or
    \draw[fill=sA] (\sx,#3) rectangle ++(\cw,\ch);
    \node at (\sx+0.5*\cw,#3+0.5*\ch) {\scriptsize$#2$};
    \pgfmathsetmacro\nx{\sx+\cw}%
  \or
    \draw[fill=sB] (\sx,#3) rectangle ++(\cw,\ch);
    \node at (\sx+0.5*\cw,#3+0.5*\ch) {\scriptsize$#2$};
    \pgfmathsetmacro\nx{\sx+\cw}%
  \or
    \fill[tr] (\sx,#3) rectangle ++(3*\cw,\ch);
    \fill[ex] (\sx+3*\cw-\sw,#3) rectangle ++(\sw,\ch);
    \draw (\sx,#3) rectangle ++(3*\cw,\ch);
    \node at (\sx+1.5*\cw,#3+0.5*\ch) {\scriptsize$#2$};
    \pgfmathsetmacro\nx{\sx+3*\cw}%
  \or
    \draw[fill=xr] (\sx,#3) rectangle ++(0.5*\cw,\ch);
    \node[text=white] at (\sx+0.25*\cw,#3+0.5*\ch) {\scriptsize$#2$};
    \pgfmathsetmacro\nx{\sx+0.5*\cw}%
  \fi
  \global\let\sx\nx}
\newcommand{\strip}[4]{%
  \xdef\sx{#1}%
  \foreach \t/\l in {#3} {\piece{\t}{\l}{#2}}
  \node[anchor=north east,inner sep=1pt] at (\sx,#2-0.04) {\scriptsize$#4$};}
\newcommand{\budget}[3]{% left x, y of strip, list
  \foreach \b [count=\n from 0] in {#3} {
    \ifcase\b \def\bc{white}\or \def\bc{ex}\or \def\bc{xr}\fi
    \draw[fill=\bc,line width=0.3pt] (#1+0.22*\n,#2-0.28) rectangle ++(0.18,0.18);}}

\def\fw{0.62}\def\fh{0.42}
\newcommand{\fcell}[4]{% x, y, fill, label
  \draw[fill=#3] (#1,#2) rectangle ++(\fw,\fh);
  \node at (#1+0.5*\fw,#2+0.5*\fh) {\scriptsize$#4$};}
\newcommand{\ftriple}[5]{% x, y, three offsets
  \fill[tr] (#1,#2) rectangle ++(3*\fw,\fh);
  \fill[ex] (#1+3*\fw-0.08,#2) rectangle ++(0.08,\fh);
  \draw[densely dotted] (#1+\fw,#2) -- ++(0,\fh) (#1+2*\fw,#2) -- ++(0,\fh);
  \draw (#1,#2) rectangle ++(3*\fw,\fh);
  \node at (#1+0.5*\fw,#2+0.5*\fh) {\scriptsize$#3$};
  \node at (#1+1.5*\fw,#2+0.5*\fh) {\scriptsize$#4$};
  \node at (#1+2.5*\fw,#2+0.5*\fh) {\scriptsize$#5$};}
\newcommand{\sq}[3]{\draw[fill=#3,line width=0.3pt] (#1,#2) rectangle ++(0.26,0.26);}

\title{An Exponential Lower Bound on the Migration Factor\\
for Online Makespan Scheduling}
\author{%
  Max A. Deppert\\
  {\small Department of Computer Science}\\
  {\small Kiel University, Kiel, Germany}\\
  {\small \href{mailto:max.deppert@cs.uni-kiel.de}{\texttt{max.deppert@cs.uni-kiel.de}}}
  \and
  David Fischer\\
  {\small Czech Institute of Informatics, Robotics, and Cybernetics (CIIRC)}\\
  {\small Czech Technical University in Prague, Prague, Czech Republic}\\
  {\small \href{mailto:david.fischer@cvut.cz}{\texttt{david.fischer@cvut.cz}}}
  \and
  Corinna Mathwieser\\
  {\small Institute for Mathematical and Computational Engineering}\\
  {\small Pontificia Universidad Católica de Chile, Santiago, Chile}\\
  {\small \href{mailto:corinna.mathwieser@uc.cl}{\texttt{corinna.mathwieser@uc.cl}}}
  \and
  José Verschae\\
  {\small Institute for Mathematical and Computational Engineering}\\
  {\small Pontificia Universidad Católica de Chile, Santiago, Chile}\\
  {\small \href{mailto:jverschae@uc.cl}{\texttt{jverschae@uc.cl}}}
}
\date{}

\begin{document}
\maketitle

\begin{abstract}
We consider online makespan minimization on identical machines with bounded migration:
when a job of size $p$ arrives, previously assigned jobs of total size at most $\beta p$ may
be reassigned. We show that every $(1+\eps)$-competitive algorithm has migration factor
$\beta \ge 2^{\Omega(1/\eps)}$; in particular $\beta$ cannot be polynomial in $1/\eps$. This answers
an open question of Sanders, Sivadasan, and Skutella (Math.\ Oper.\ Res., 2009) in the negative. The proof rests on a family of
instances on $2^k-1$ machines with integral job sizes $O(k)$ and optimal makespan $\Theta(k)$ whose
optimal schedule is unique, and such that after the arrival of one further job the
optimal schedule is again unique and differs from the old one on every machine.
\end{abstract}

% ==================================================================
\paragraph{Use of AI.}
Claude Fable~5.2 (Anthropic) found the construction used to prove our
lower bound. We verified the construction and the proof and take full
responsibility for the contents of this paper.

\section{Introduction}

We study online makespan minimization on $m$ identical parallel machines.
Each job $j$ has a processing time $p_j$ and must be assigned to a single
machine. The load of a machine is the total processing time of its jobs,
and the makespan is the maximum machine load. 

When all jobs are known in
advance, the problem admits a polynomial-time approximation scheme due to
Hochbaum and Shmoys~\cite{HochbaumShmoys1987}. In the online model, jobs arrive one at a time, and each job must
be assigned irrevocably upon arrival. An algorithm is $\rho$\emph{-competitive}
if, after each arrival, its makespan is at most $\rho$ times the optimal
makespan for the jobs seen so far. Graham's list-scheduling algorithm
assigns each arriving job to a machine of minimum load and has a 
competitive ratio of $2-1/m$~\cite{Graham1966}.

\paragraph{Migration.}
An assignment that balances the current loads may leave little room for a
large job that arrives later. To allow earlier assignments to be revised
while limiting the amount of volume moved, Sanders, Sivadasan, and Skutella
\cite{SandersSivadasanSkutella2009} introduced the \emph{migration factor} for online scheduling. When a job $j$ arrives,
an algorithm with migration factor $\beta$ may reassign previously
scheduled jobs of total processing time at most $\beta p_j$.

\paragraph{Related work.}
Sanders, Sivadasan, and Skutella
showed that maintaining an optimal makespan can require a migration factor
of $\Omega(m)$ at a single arrival~\cite[Lemma~6.1]{SandersSivadasanSkutella2009}. Their instance
forces a $(1+\varepsilon)$-competitive algorithm to be optimal only for $\varepsilon<1/m$, which yields a lower
bound of $\Omega(1/\varepsilon)$ on the migration factor. For every fixed $\varepsilon>0$, they
gave a $(1+\varepsilon)$-competitive algorithm with migration factor
$2^{O((1/\varepsilon)\log^2(1/\varepsilon))}$, independent of $m$~\cite[Theorem~6.2]{SandersSivadasanSkutella2009}.
Since this bound is exponential in $1/\varepsilon$, they asked whether a migration factor
polynomial in $1/\varepsilon$ is possible, and left this as an open problem~\cite[Section~6]{SandersSivadasanSkutella2009}.
G\'alvez, Soto, and Verschae~\cite{GalvezSotoVerschae2018} later described this question as a major
open problem in the area. For the preemptive version of
makespan minimization, where portions of a job may move separately,
Epstein and Levin~\cite{EpsteinLevin2014} showed that a migration factor
of $1-1/m$ suffices to maintain an optimal schedule.

G\'alvez, Soto, and Verschae~\cite{GalvezSotoVerschae2018} study migration for
\emph{machine covering}, where the objective is to maximize the minimum
machine load. For covering, they gave a $(4/3+\varepsilon)$-competitive
algorithm with migration factor $O(\varepsilon^{-3}\log(1/\varepsilon))$
and proved a lower bound of $17/16$ on the competitive ratio of any
algorithm with constant migration factor. Hence, for machine covering, no
$(1+\varepsilon)$-competitive algorithm with a migration factor depending only on $\varepsilon$
exists for small $\varepsilon$, and the question of polynomial versus exponential migration only arises
for makespan minimization. Under amortized migration, where the accumulated volume of migrated jobs must be at most $\beta$ times the total volume arrived so far,
Skutella and Verschae~\cite{SkutellaVerschae2016} considered a model
in which jobs may be added or removed. For both makespan minimization
and machine covering, they gave $(1+\varepsilon)$-competitive algorithms
with amortized migration factor at most
$2^{O((1/\varepsilon)\log^2(1/\varepsilon))}$.

The corresponding question for online bin packing has a positive answer.
Epstein and Levin~\cite{EpsteinLevin2009} gave an asymptotic approximation
scheme with a migration factor depending only on $\varepsilon$.
Jansen and Klein~\cite{JansenKlein2013} showed that a migration factor
polynomial in $1/\varepsilon$ suffices for an asymptotic competitive
ratio of $1+\varepsilon$. Berndt, Jansen, and
Klein~\cite{BerndtJansenKlein2015} obtained the same asymptotic guarantee
with polynomial migration in the fully dynamic setting, where items may
both arrive and depart.

\paragraph{Our contribution.}
We prove that every deterministic $(1+\varepsilon)$-competitive algorithm
for online makespan minimization requires a migration factor of
$2^{\Omega(1/\varepsilon)}$, ruling out polynomial migration. On $2^k-1$
machines, we construct an integral instance in which a job of size four
raises the optimum from $880k$ to $880k+1$. Choosing $k=\Theta(1/\varepsilon)$
with $\varepsilon(880k+1)<1$ forces the algorithm to be optimal both
before and after the arrival. Every machine must then give up jobs of
total processing time $\Omega(k)$.

This answers the open question of Sanders, Sivadasan, and
Skutella~\cite[Section~6]{SandersSivadasanSkutella2009} in the negative: no $(1+\varepsilon)$-competitive algorithm
has a migration factor polynomial in $1/\varepsilon$. Since our instances require a number of
machines that grows with $1/\varepsilon$, the bound does not apply when the number of machines is fixed. Together with the upper bound
of~\cite{SandersSivadasanSkutella2009}, our result shows that the best possible migration factor is exponential in
$1/\varepsilon$, and that the exponent $O((1/\varepsilon)\log^2(1/\varepsilon))$ of their bound is tight up to polylogarithmic factors. Since identical machines and arrival-only sequences are special
cases, the lower bound also holds for uniformly related and unrelated machines and for the fully
dynamic setting in which jobs may also depart.

\section{Model and results}

We formalize the model from the introduction. For a set $L$ of jobs we write $p(L)=\sum_{j\in L}p_j$. An
\emph{assignment} of a finite set $J$ of jobs to the $m$ machines is a map $\sigma\colon J\to\{1,\dots,m\}$, and $\OPT(J)$
denotes the minimum makespan of an assignment of $J$. The number $m$ is known in advance, and the jobs
$j_1,j_2,\dots,j_n$ arrive one by one; after the arrival of $j_t$ the algorithm outputs an assignment $\sigma_t$
of $J_t=\{j_1,\dots,j_t\}$. A job $j_s$ with $s<t$ is \emph{migrated at time $t$} if $\sigma_t(j_s)\ne\sigma_{t-1}(j_s)$. The algorithm
has \emph{migration factor} $\beta$ if, for every input and every $t$, the jobs migrated at time $t$ have total size
at most $\beta\,p_{j_t}$, and it is \emph{$(1+\eps)$-competitive} if, for every input and every $t$, the makespan of
$\sigma_t$ is at most $(1+\eps)\OPT(J_t)$.

\begin{theorem}\label{thm:main}
Let $k\ge2$ be an integer and let $0<\eps<\frac{1}{880k+1}$. Every deterministic online
algorithm that is $(1+\eps)$-competitive on inputs with $m=2^k-1$ machines has migration factor
at least
\[
  \tfrac{165}{4}\,k\,(2^k-1)\;>\;2^k .
\]
\end{theorem}

\begin{corollary}\label{cor:main}
Let $0<\eps\le 1/1762$. Every deterministic $(1+\eps)$-competitive online algorithm for
makespan minimization on identical machines has migration factor larger than $2^{1/(880\eps)-2}$. In
particular, there is no family of $(1+\eps)$-competitive algorithms whose migration factor is bounded
by a polynomial in $1/\eps$.
\end{corollary}

Both statements follow from an offline statement on the sensitivity of optimal schedules. The following theorem compares optimal assignments immediately before and after a single arrival. Integrality will then turn this offline comparison into an online lower bound.

\begin{theorem}\label{thm:offline}
For every integer $k\ge2$ there are a set $I$ of jobs with integral sizes between $55k$
and $715k$ and a job $x$ of size $4$ such that the following holds on $m=2^k-1$ machines, where
$T=880k$.
\begin{enumerate}[label=\textup{(\alph*)}]
\item $\OPT(I)=T$, and $I$ has exactly one assignment $S$ of makespan $T$, up to permuting the
  machines and permuting jobs of equal size. In $S$ one machine has load $T-1$ and all other
  machines have load $T$.
\item $\OPT(I\cup\{x\})=T+1$, and $I\cup\{x\}$ has exactly one assignment $S'$ of makespan $T+1$, in
  the same sense.
\item Whenever $S$ and $S'$ are realized on the same $m$ machines, every machine holds in $S$ jobs
  of total size at least $165k$ that it does not hold in $S'$. In particular, jobs of total size at
  least $165k\,(2^k-1)$ have to be reassigned.
\end{enumerate}
\end{theorem}

% ==================================================================
\section{The construction at a glance}

This section describes the instance of Theorem~\ref{thm:offline} informally; the precise definitions follow in
Section~\ref{sec:instance}.

Fix $k\ge2$. The $m=2^k-1$ machines are thought of as the nodes of a complete binary tree
with $k$ levels. Level $i$ consists of $2^{i-1}$ machines; the machine of level $1$ is the root, the machines
of level $k$ are the leaves, and all machines that are not leaves are inner machines. Every machine
carries one big job. A big job is longer than half the makespan and its size depends only on the
level, so the big jobs merely leave a prescribed amount of room on the machines of each level.
All other jobs are light. Besides the new job $x$, the light jobs are classified as singles $a_0,\dots,a_k$ and triples
$b_2,\dots,b_k$; there are $2^j$ copies of $a_j$ and $2^{i-1}$ copies of $b_i$. A triple $b_i$ is a stand-in for the bundle
of one single $a_{i-1}$ and two singles $a_i$, but it is one time unit longer than this bundle.

Figure~\ref{fig:k3} shows the two assignments for $k=3$. In $S$, every inner machine holds one single
and two triples, which one can think of as the triples of its two children, and every leaf holds
three singles. In $S'$, the root holds $x$ and seven singles, and every other machine holds its own
triple, together with four singles if it is an inner machine.

The sizes are chosen in such a way that, in every assignment of makespan at most $T+1$,
the light jobs on a machine of level $i$ have a fixed number of units and a fixed total offset
(Lemma~\ref{lem:normal}). This ties the jobs to the levels. What remains free is the number of triples on each
machine, and this is where the single time units matter: a machine of level $i$ can afford $e_i$ triples
at makespan $T$, where $(e_1,\dots,e_k)=(3,2,\dots,2,0)$, and one more at makespan $T+1$.

Before the arrival of $x$, a leaf cannot afford a triple. So all triples are on inner machines; as
there are exactly twice as many triples as inner machines and no machine has room for three
of them, every inner machine holds two. The offsets then leave only the assignment $S$.
The budget $0$ of the leaves is essential here: if a leaf could afford one triple, a triple $b_k$ on a
machine of level $k-1$ could be exchanged with the three singles of one of its children, which
would give a second assignment of makespan $T$.

The job $x$ costs as much as four triples. It therefore fits only on the root, and only if the
makespan rises to $T+1$ and the root gives up both of its triples. The offsets leave these two
triples no place but the two machines of level $2$, which in turn have to give up their triples,
and so on, down to the leaves, which can afford one triple each only because the makespan has
increased by one. In the end every triple has moved one level down and every single except $a_0$
has moved up, most of them by two levels (Figure~\ref{fig:exchange}).
The size $4$ of $x$ is chosen so that $x$ fits only on the root, which is also why the root has
budget $3$ and one idle time unit in $S$. A new job of size $3$ would fit on a machine of level $k-1$,
whose two triples could then be exchanged with the singles of its two children, and only three
machines would have to change.

% ------------------------------------------------------------------
\begin{figure}[p]
\centering
\begin{tikzpicture}[font=\small,x=1.3cm,y=1.3cm]
  % ---------------- (a) ----------------
  \node[anchor=west] at (-1.4,1.0) {(a) the assignment $S$ of $I$, makespan $T$};
  \foreach \y/\l in {0/1,-1.35/2,-2.7/3}
    \node[anchor=west] at (-1.4,\y+0.21) {level \l};
  % tree lines
  \draw[gray,thin] (5.30,0) -- (2.30,-0.93) (5.30,0) -- (8.30,-0.93);
  \foreach \p/\c in {2.30/1.00,2.30/3.60,8.30/7.00,8.30/9.60}
    \draw[gray,thin] (\p,-1.35) -- (\c,-2.28);
  % strips
  \strip{3.55}{0}{1/a_0,3/b_2,3/b_2}{T-1}
  \budget{3.55}{0}{1,1,0}
  \foreach \x in {0.55,6.55}{
    \strip{\x}{-1.35}{1/a_1,3/b_3,3/b_3}{T}
    \budget{\x}{-1.35}{1,1}}
  \foreach \x in {0.25,2.85,6.25,8.85}{
    \strip{\x}{-2.7}{2/a_2,2/a_3,2/a_3}{T}}

  % ---------------- (b) ----------------
  \begin{scope}[yshift=-6.4cm]
  \node[anchor=west] at (-1.4,1.0) {(b) the assignment $S'$ of $I\cup\{x\}$, makespan $T+1$};
  \foreach \y/\l in {0/1,-1.35/2,-2.7/3}
    \node[anchor=west] at (-1.4,\y+0.21) {level \l};
  \begin{scope}[ex,-{Stealth[length=4pt]},semithick]
    \draw (5.30,-0.02) -- node[pos=0.45,fill=white,inner sep=1pt,text=black] {\tiny$b_2$} (2.30,-0.90);
    \draw (5.30,-0.02) -- node[pos=0.45,fill=white,inner sep=1pt,text=black] {\tiny$b_2$} (8.30,-0.90);
    \foreach \p/\c in {2.30/1.00,2.30/3.60,8.30/7.00,8.30/9.60}
      \draw (\p,-1.352) -- node[pos=0.45,fill=white,inner sep=1pt,text=black] {\tiny$b_3$} (\c,-2.25);
  \end{scope}
  \strip{3.55}{0}{1/a_0,1/a_1,1/a_1,2/a_2,2/a_2,2/a_2,2/a_2,4/x}{T+1}
  \budget{3.55}{0}{2,2,2,2}
  \foreach \x in {0.55,6.55}{
    \strip{\x}{-1.35}{3/b_2,2/a_3,2/a_3,2/a_3,2/a_3}{T-1}
    \budget{\x}{-1.35}{1,0,0}}
  \foreach \x in {0.25,2.85,6.25,8.85}{
    \strip{\x}{-2.7}{3/b_3}{T+1}
    \budget{\x}{-2.7}{1}}
  \end{scope}
\end{tikzpicture}
\caption{The assignments $S$ and $S'$ for $k=3$ ($m=7$ machines, $T=2640$; the sizes are listed
in Appendix~\ref{app:k3}). Each strip shows the light jobs of one machine, one cell per unit; the big jobs
are not drawn. The dark stripe at the end of a triple stands for its extra time unit. The squares
below a strip show how many extra time units the machine can afford, which is $e_i$ in (a) and
$e_i+1$ in (b): dark squares are used by triples, red squares by $x$, and white squares are idle time.
The number at the right is the load. The arrows in (b) indicate that every triple has moved
from a machine to one of its children.}
\label{fig:k3}

\vspace{1.5em}

\begin{tikzpicture}[font=\small,x=1.12cm,y=1.12cm,
  box/.style={draw,fill=nd,minimum width=1.25cm,minimum height=0.45cm,inner sep=0pt},
  tri/.style={ex,semithick,-{Stealth[length=4pt]}},
  sgl/.style={blu,semithick,-{Stealth[length=4pt]}}]
  \foreach \y/\l in {0/i-2,-1.1/i-1,-2.2/i,-3.3/i+1,-4.4/i+2}
    \node[anchor=east] at (-0.2,\y) {level $\l$};
  \node[box] (gp) at (4.5,0) {};
  \node[box] (p) at (4.5,-1.1) {};
  \node[box,fill=bg!80] (v) at (4.5,-2.2) {\scriptsize$v$};
  \node[box] (c1) at (2.4,-3.3) {};
  \node[box] (c2) at (6.6,-3.3) {};
  \node[box] (g1) at (0.9,-4.4) {};
  \node[box] (g2) at (3.1,-4.4) {};
  \node[box] (g3) at (5.9,-4.4) {};
  \node[box] (g4) at (8.1,-4.4) {};
  \draw[gray!60,thin] (gp) -- (p) (c1) -- (g1) (c1) -- (g2) (c2) -- (g3) (c2) -- (g4);
  \draw[tri] (p) -- node[right,text=black] {\scriptsize$b_i$} (v);
  \draw[tri] (v.south west) -- node[above,pos=0.35,text=black] {\scriptsize$b_{i+1}$} (c1.north);
  \draw[tri] (v.south east) -- node[above,pos=0.35,text=black] {\scriptsize$b_{i+1}$} (c2.north);
  \draw[sgl] (v.north west) to[out=130,in=200] node[left,pos=0.5,text=black] {\scriptsize$a_{i-1}$} (gp.west);
  \draw[sgl] (g1.north) to[out=90,in=170] (v.west);
  \draw[sgl] (g2.north) to[out=60,in=260] (v.south);
  \draw[sgl] (g3.north) to[out=120,in=280] (v.south);
  \draw[sgl] (g4.north) to[out=90,in=10] (v.east);
  \node at (4.5,-3.8) {\scriptsize$4\times a_{i+1}$};
  % legend
  \draw[tri] (8.2,0.1) -- ++(0.7,0) node[right,text=black] {\scriptsize triple: one level down};
  \draw[sgl] (8.2,-0.2) -- ++(0.7,0) node[right,text=black] {\scriptsize single: two levels up};
\end{tikzpicture}
\caption{The exchange around a machine $v$ of level $i$, $3\le i\le k-2$, when passing from $S$ to $S'$.
The machine $v$ hands its two triples $b_{i+1}$ to its children and its single $a_{i-1}$ to its grandparent;
it receives its own triple $b_i$ from its parent and four singles $a_{i+1}$ from its grandchildren. Near
the root and near the leaves the singles move by fewer levels: $a_1$ and $a_k$ move up by one level,
and $a_0$ stays.}
\label{fig:exchange}
\end{figure}

% ==================================================================
\section{The instance}\label{sec:instance}

Fix an integer $k\ge2$ and put
\[
  m=2^k-1,\qquad A=55k,\qquad T=16A=880k.
\]
Let $\varphi_0<\varphi_1<\varphi_2<\cdots$ be the nonnegative integers that are not congruent to $2$ modulo $3$, that
is, $\varphi_j=\lfloor 3j/2\rfloor$: the sequence starts $0,1,3,4,6,7,9,\dots$
These numbers will be the offsets of the singles. The proof needs only that they increase,
that they grow linearly, and that $2\varphi_{i+1}-\varphi_i$ is never one of them (which holds because this
number is always congruent to $2$ modulo $3$); the paragraph \emph{Why these offsets} below explains
the role of each property.

\paragraph{Levels.} Each level $i\in\{1,\dots,k\}$ has a number of units $u_i$, an offset target $\Phi_i$ and a budget
$e_i$, see Table~\ref{tab:levels}. For $k=2$ there is no level with $1<i<k$.

\begin{table}[ht]
\centering
\begin{tabular}{lllll}
\toprule
level $i$ & machines & units $u_i$ & offset target $\Phi_i$ & budget $e_i$\\
\midrule
$1$ (root) & $1$ & $7$ & $\varphi_0+2\varphi_1+4\varphi_2$ & $3$\\
$1<i<k$ & $2^{i-1}$ & $7$ & $\varphi_{i-1}+2\varphi_i+4\varphi_{i+1}$ & $2$\\
$k$ (leaves) & $2^{k-1}$ & $3$ & $\varphi_{k-1}+2\varphi_k$ & $0$\\
\bottomrule
\end{tabular}
\caption{The levels.}
\label{tab:levels}
\end{table}

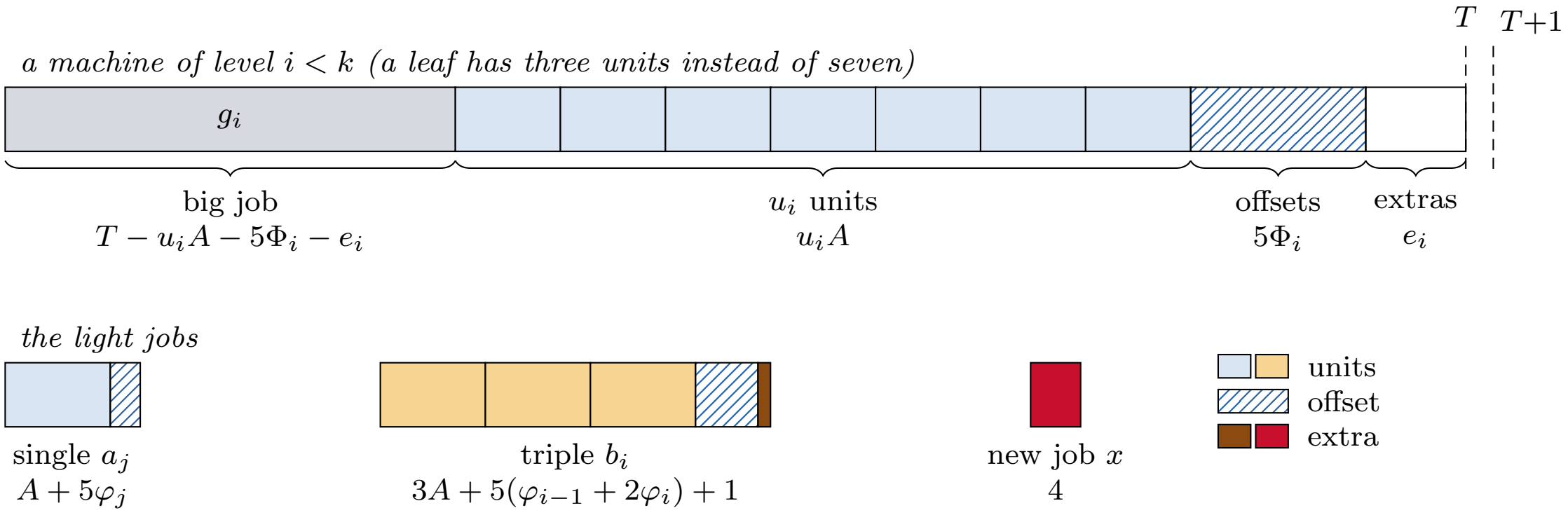
\begin{figure}[ht]
\centering
\begin{tikzpicture}[font=\small,x=1.18cm,y=1.1cm]
  % top: a machine
  \node[anchor=west,font=\scriptsize\itshape] at (0,0.75) {a machine of level $i<k$ (a leaf has three units instead of seven)};
  \draw[fill=bg!70] (0,0) rectangle (3.6,0.55) node[midway] {\scriptsize$g_i$};
  \foreach \j in {0,...,6}
    \draw[fill=sA!70] (3.6+0.84*\j,0) rectangle ++(0.84,0.55);
  \draw[pattern=north east lines,pattern color=blu] (9.48,0) rectangle (10.88,0.55);
  \draw (10.88,0) rectangle (11.68,0.55);
  \draw[densely dashed] (11.68,-0.15) -- (11.68,0.95) node[above] {\scriptsize$T$};
  \draw[densely dashed] (11.9,-0.15) -- (11.9,0.95) node[above right=-2pt] {\scriptsize$T{+}1$};
  \draw[decorate,decoration={brace,mirror,amplitude=4pt}] (0,-0.08) -- (3.6,-0.08)
    node[midway,below=4pt,align=center,font=\scriptsize] {big job\\$T-u_iA-5\Phi_i-e_i$};
  \draw[decorate,decoration={brace,mirror,amplitude=4pt}] (3.6,-0.08) -- (9.48,-0.08)
    node[midway,below=4pt,align=center,font=\scriptsize] {$u_i$ units\\$u_iA$};
  \draw[decorate,decoration={brace,mirror,amplitude=4pt}] (9.48,-0.08) -- (10.88,-0.08)
    node[midway,below=4pt,align=center,font=\scriptsize] {offsets\\$5\Phi_i$};
  \draw[decorate,decoration={brace,mirror,amplitude=4pt}] (10.88,-0.08) -- (11.68,-0.08)
    node[midway,below=4pt,align=center,font=\scriptsize] {extras\\$e_i$};
  % bottom: light jobs
  \begin{scope}[yshift=-2.6cm]
    \node[anchor=west,font=\scriptsize\itshape] at (0,0.75) {the light jobs};
    \draw[fill=sA!70] (0,0) rectangle (0.84,0.55);
    \draw[pattern=north east lines,pattern color=blu] (0.84,0) rectangle (1.08,0.55);
    \node[align=center,font=\scriptsize,below] at (0.54,-0.02) {single $a_j$\\$A+5\varphi_j$};
    \foreach \j in {0,1,2}
      \draw[fill=tr] (3.0+0.84*\j,0) rectangle ++(0.84,0.55);
    \draw[pattern=north east lines,pattern color=blu] (5.52,0) rectangle (6.02,0.55);
    \draw[fill=ex] (6.02,0) rectangle (6.12,0.55);
    \node[align=center,font=\scriptsize,below] at (4.56,-0.02) {triple $b_i$\\$3A+5(\varphi_{i-1}+2\varphi_i)+1$};
    \draw[fill=xr] (8.2,0) rectangle (8.6,0.55);
    \node[align=center,font=\scriptsize,below] at (8.4,-0.02) {new job $x$\\$4$};
    % legend
    \draw[fill=sA!70] (9.7,0.42) rectangle ++(0.26,0.2); \draw[fill=tr] (10.0,0.42) rectangle ++(0.26,0.2);
    \node[anchor=west,font=\scriptsize] at (10.3,0.52) {units};
    \draw[pattern=north east lines,pattern color=blu] (9.7,0.12) rectangle ++(0.56,0.2);
    \node[anchor=west,font=\scriptsize] at (10.3,0.22) {offset};
    \draw[fill=ex] (9.7,-0.18) rectangle ++(0.26,0.2); \draw[fill=xr] (10.0,-0.18) rectangle ++(0.26,0.2);
    \node[anchor=west,font=\scriptsize] at (10.3,-0.08) {extra};
  \end{scope}
\end{tikzpicture}
\caption{Sizes as three-digit numbers (schematic, not to scale). Top: next to its big job, a
machine of level $i$ has room $u_iA+5\Phi_i+e_i$ at makespan $T$, and one more time unit at makespan
$T+1$. Bottom: every light job consists of whole units of length $A$, an offset and an extra. By
Lemma~\ref{lem:normal}, in every assignment of makespan at most $T+1$ the three parts are filled separately:
exactly $u_i$ units, offsets summing to exactly $\Phi_i$, and extras within the budget.}
\label{fig:digits}
\end{figure}

\paragraph{Jobs.} The jobs are listed in Table~\ref{tab:jobs}. We write $I$ for the set of all singles, triples and big jobs,
and $I^+=I\cup\{x\}$. Jobs of the same type are not distinguished. Singles, triples and the job $x$
are called \emph{light}. Every light job has a number of \emph{units}, an \emph{offset} and an \emph{extra} as given in the
table, and its size is $\units\cdot A+5\cdot\mathrm{offset}+\mathrm{extra}$. For a set $L$ of light jobs we write $\units(L)$,
$\off(L)$ and $\ext(L)$ for the respective sums; thus
\begin{equation}\label{eq:size}
  p(L)=\units(L)\cdot A+5\cdot\off(L)+\ext(L).
\end{equation}
In other words, the size of a light job is a three-digit number with the digits (units, offset, extra)
and the place values $A$, $5$ and $1$. The big job $g_i$ leaves room $u_iA+5\Phi_i+e_i$ on its machine at
makespan $T$, which is the three-digit number $(u_i,\Phi_i,e_i)$. Lemma~\ref{lem:normal} below states that no carries
occur between the digits; see Figure~\ref{fig:digits}.

\begin{figure}[ht]
\centering
\begin{tikzpicture}[font=\small,x=1.45cm,y=1.12cm]
  % inner machine, three rows
  \node[font=\scriptsize\itshape] at (2.17,1.45) {inner machine of level $i$};
  % row 1: S
  \node[anchor=east,align=right,font=\scriptsize] at (-0.1,0.21) {two triples, extra 2\\in $S$};
  \node[font=\scriptsize] at (0.31,0.7) {$a_{i-1}$};
  \node[font=\scriptsize] at (1.55,0.7) {$b_{i+1}$};
  \node[font=\scriptsize] at (3.41,0.7) {$b_{i+1}$};
  \fcell{0}{0}{sA}{\varphi_{i-1}}
  \ftriple{0.62}{0}{\varphi_i}{\varphi_{i+1}}{\varphi_{i+1}}
  \ftriple{2.48}{0}{\varphi_i}{\varphi_{i+1}}{\varphi_{i+1}}
  % row 2: S', i>=2
  \node[anchor=east,align=right,font=\scriptsize] at (-0.1,-1.29) {one triple, extra 1\\in $S'$ if $i\ge2$};
  \node[font=\scriptsize] at (0.93,-0.8) {$b_i$};
  \foreach \j in {0,...,3} \node[font=\scriptsize] at (2.17+0.62*\j,-0.8) {$a_{i+1}$};
  \ftriple{0}{-1.5}{\varphi_{i-1}}{\varphi_i}{\varphi_i}
  \foreach \j in {0,...,3} {\fcell{1.86+0.62*\j}{-1.5}{sB}{\varphi_{i+1}}}
  % row 3: S', i=1
  \node[anchor=east,align=right,font=\scriptsize] at (-0.1,-2.79) {no triple, extra 0\\in $S'$ if $i=1$ (with $x$)};
  \node[font=\scriptsize] at (0.31,-2.3) {$a_{i-1}$};
  \node[font=\scriptsize] at (0.93,-2.3) {$a_i$};
  \node[font=\scriptsize] at (1.55,-2.3) {$a_i$};
  \foreach \j in {0,...,3} \node[font=\scriptsize] at (2.17+0.62*\j,-2.3) {$a_{i+1}$};
  \fcell{0}{-3}{sA}{\varphi_{i-1}}
  \fcell{0.62}{-3}{sA}{\varphi_i}
  \fcell{1.24}{-3}{sA}{\varphi_i}
  \foreach \j in {0,...,3} {\fcell{1.86+0.62*\j}{-3}{sB}{\varphi_{i+1}}}
  % leaf
  \node[font=\scriptsize\itshape] at (6.53,-0.35) {leaf};
  \node[font=\scriptsize] at (6.53,-0.8) {$b_k$};
  \ftriple{5.6}{-1.5}{\varphi_{k-1}}{\varphi_k}{\varphi_k}
  \node[anchor=west,align=left,font=\scriptsize] at (7.55,-1.29) {extra 1\\in $S'$};
  \node[font=\scriptsize] at (5.91,-2.3) {$a_{k-1}$};
  \node[font=\scriptsize] at (6.53,-2.3) {$a_k$};
  \node[font=\scriptsize] at (7.15,-2.3) {$a_k$};
  \fcell{5.6}{-3}{sA}{\varphi_{k-1}}
  \fcell{6.22}{-3}{sB}{\varphi_k}
  \fcell{6.84}{-3}{sB}{\varphi_k}
  \node[anchor=west,align=left,font=\scriptsize] at (7.55,-2.79) {extra 0\\in $S$};

  % budgets
  \begin{scope}[yshift=-5.4cm,x=1.25cm,y=1cm,font=\scriptsize]
    \node at (2.6,0) {level 1};
    \node at (5.4,0) {levels $1<i<k$};
    \node at (8.3,0) {level $k$};
    \node[anchor=east] at (1.3,-0.75) {in $S$ (makespan $T$)};
    \node[anchor=east] at (1.3,-1.55) {in $S'$ (makespan $T+1$)};
    % S
    \sq{2.0}{-0.88}{ex}\sq{2.3}{-0.88}{ex}\sq{2.6}{-0.88}{white}
    \node[anchor=west] at (3.1,-0.75) {2 of 3};
    \sq{4.9}{-0.88}{ex}\sq{5.2}{-0.88}{ex}
    \node[anchor=west] at (6.0,-0.75) {2 of 2};
    \node at (8.3,-0.75) {no budget};
    % S'
    \sq{2.0}{-1.68}{xr}\sq{2.3}{-1.68}{xr}\sq{2.6}{-1.68}{xr}\sq{2.9}{-1.68}{xr}
    \node[anchor=west] at (3.3,-1.55) {4 of 4};
    \sq{4.9}{-1.68}{ex}\sq{5.2}{-1.68}{white}\sq{5.5}{-1.68}{white}
    \node[anchor=west] at (6.0,-1.55) {1 of 3};
    \sq{7.9}{-1.68}{ex}
    \node[anchor=west] at (8.3,-1.55) {1 of 1};
    % legend
    \draw[fill=ex] (2.4,-2.38) rectangle ++(0.2,0.2); \node[anchor=west] at (2.65,-2.28) {extra time unit of a triple};
    \draw[fill=xr] (6.2,-2.38) rectangle ++(0.2,0.2); \node[anchor=west] at (6.45,-2.28) {the job $x$};
    \draw[fill=white] (8.6,-2.38) rectangle ++(0.2,0.2); \node[anchor=west] at (8.85,-2.28) {idle time};
  \end{scope}
\end{tikzpicture}
\caption{Top: the ways in which the units of a machine are grouped into jobs in $S$ and $S'$.
The numbers in the cells are the offsets of the units. On an inner machine the units are the
same in all three rows, and on a leaf in both rows; the rows differ only in the number of triples
and hence in the total extra. Bottom: the budget for extras ($e_i$ at makespan $T$ and $e_i+1$ at
makespan $T+1$) and its use in $S$ and in $S'$. The job $x$ uses up the whole budget of the root,
and a leaf can afford a triple only at makespan $T+1$.}
\label{fig:budgets}
\end{figure}
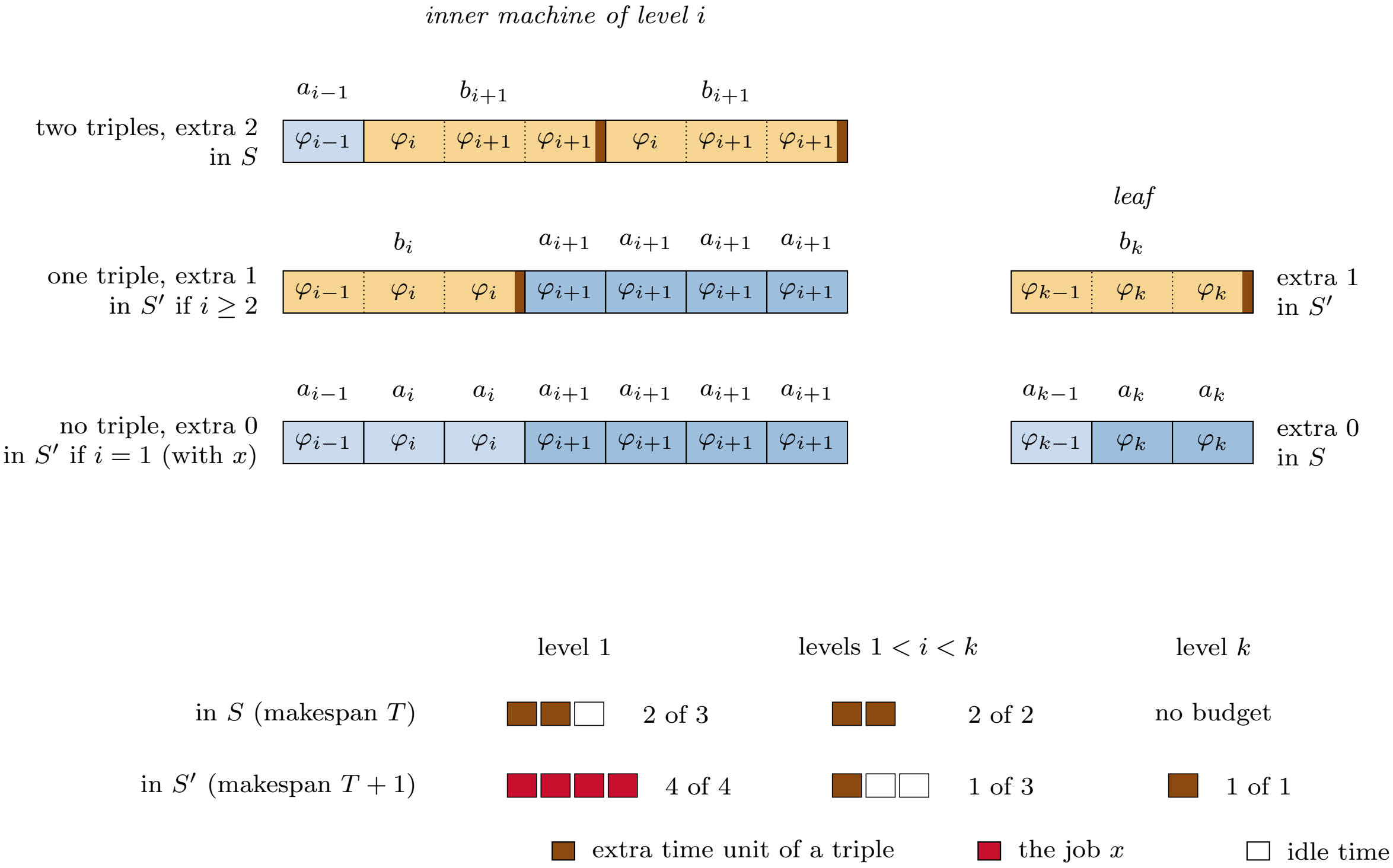

\paragraph{What the three digits do.} The three digits play different roles. The units fix
\emph{how many} units a machine holds. The offsets fix \emph{which} units it holds: think of a single $a_j$
as one unit with label $\varphi_j$ and of a triple $b_i$ as three units with labels $\varphi_{i-1},\varphi_i,\varphi_i$; the
offset of a job is the sum of the labels of its units. The extras fix \emph{how these units are grouped
into jobs}. Indeed, a triple $b_i$ has the same units and the same offset as the bundle $a_{i-1}+2{\times}a_i$,
and only its extra distinguishes it from this bundle. For example, the root may hold $a_0+2{\times}b_2$,
or $a_0+b_2+a_1+2{\times}a_2$, or $a_0+2{\times}a_1+4{\times}a_2$; all three have seven units and offset $\Phi_1$, and
they differ only in the number of triples (compare Figure~\ref{fig:budgets}). Accordingly, the proofs of
Lemmas~\ref{lem:before} and~\ref{lem:after} proceed in two stages. First, the budgets $e_i$, together with a counting
argument over all machines, determine how many triples each machine holds. Then the offset
targets determine, level by level from the root downwards, which jobs these are: among the
jobs not yet placed on higher levels, the intended ones are the only ones whose offsets do not
exceed $\Phi_i$, and by Lemma~\ref{lem:normal} no machine may exceed its target.

Neither part suffices on its own. Without offsets, that is, with all singles of size $A$ and all
triples of size $3A+1$, the arrival of $x$ could be handled by changing only three machines: the
root sends its two triples directly to two leaves, which can afford one triple each at makespan
$T+1$, and receives their six singles in exchange. The offsets rule this out: in every assignment
of makespan at most $T+1$, a triple $b_i$ lies on a machine of level $i-1$ or $i$ (Lemmas~\ref{lem:before}
and~\ref{lem:after}). The triples can therefore move only one level at a time, and this is what makes the
change propagate through the whole tree.

\paragraph{Why these offsets.} The proof uses three properties of the sequence $(\varphi_j)$. First,
it is strictly increasing, so that minimal offset sums are attained only by the intended jobs.
Second, it grows linearly, $\varphi_k\le3k/2$. This keeps the offsets below the place value $A=\Theta(k)$
of the units, and hence the makespan $T$ of order $k$. A faster-growing sequence such as $\varphi_j=2^j$
would make $T$ exponential in $k$, and the resulting lower bound would only be polynomial in $1/\eps$.
Third, no element of the sequence equals $2\varphi_{i+1}-\varphi_i$ for any $i$ (Lemma~\ref{lem:num}\,\ref*{N2}).
This is needed at exactly one point, in the proof of Lemma~\ref{lem:after}. There, a machine of level $i\ge2$
is already known to hold its triple $b_i$, and it needs four more units with total offset $4\varphi_{i+1}$,
made up of singles $a_l$ and triples $b_l$ with $l\ge i+1$. The intended choice is four singles $a_{i+1}$.
Monotonicity rules out every other choice except one: the triple $b_{i+1}$ together with one single.
The offset $\varphi_i+2\varphi_{i+1}$ of this triple falls short of $3\varphi_{i+1}$ by $\varphi_{i+1}-\varphi_i$, so the
single would need offset exactly $\varphi_{i+1}+(\varphi_{i+1}-\varphi_i)=2\varphi_{i+1}-\varphi_i$, and (N2) says that no
single has this offset. Such a single would let the machine keep a triple of one of its children,
and the argument would break down; for the simpler choice $\varphi_j=j$ this happens, since
$\varphi_{i+2}=2\varphi_{i+1}-\varphi_i$. In other words, no two consecutive
offsets may extend to an arithmetic progression $\varphi_i,\varphi_{i+1},\varphi_l$ within the sequence. The integers
not congruent to $2$ modulo $3$ have all three properties, because $2\varphi_{i+1}-\varphi_i$ is always congruent
to $2$ modulo $3$. Note that the sequence does contain arithmetic progressions, such as $0,3,6$; a
sequence without any three-term arithmetic progression would have to grow faster than linearly.

\begin{table}[ht]
\centering
\begin{tabular}{llcccl}
\toprule
type & copies & units & offset & extra & size\\
\midrule
single $a_j$,\ $0\le j\le k$ & $2^j$ & $1$ & $\varphi_j$ & $0$ & $A+5\varphi_j$\\
triple $b_i$,\ $2\le i\le k$ & $2^{i-1}$ & $3$ & $\varphi_{i-1}+2\varphi_i$ & $1$ & $3A+5(\varphi_{i-1}+2\varphi_i)+1$\\
new job $x$ & $1$ & $0$ & $0$ & $4$ & $4$\\
big job $g_i$,\ $1\le i\le k$ & $2^{i-1}$ & -- & -- & -- & $T-u_iA-5\Phi_i-e_i$\\
\bottomrule
\end{tabular}
\caption{The jobs. The set $I$ consists of all singles, triples and big jobs; the job $x$ arrives last.
In total $I$ has $4\cdot2^k-4$ jobs.}
\label{tab:jobs}
\end{table}

\begin{lemma}[Numerical facts]\label{lem:num}
\leavevmode
\begin{enumerate}[label=\textup{(N\arabic*)},ref=(N\arabic*)]
\item\label{N1} $0=\varphi_0<\varphi_1<\dots<\varphi_k\le 3k/2$, and $35\varphi_k+4<A$.
\item\label{N2} For every $i\ge0$ the number $2\varphi_{i+1}-\varphi_i$ is congruent to $2$ modulo $3$. In particular, it does not occur in the sequence $(\varphi_j)_{j\ge0}=(0,1,3,4,6,7,9,10,\dots)$, which consists exactly of the nonnegative integers congruent to $0$ or $1$ modulo $3$.
\item\label{N3} All sizes are positive integers. Every single has size in $[A,2A)$, every triple has size in
  $(3A,4A)$, and every big job has size in $[8A+2,\,13A]$. Jobs of different types have different
  sizes.
\end{enumerate}
\end{lemma}

\begin{proof}
Note that $\varphi_{2q}=3q$ and $\varphi_{2q+1}=3q+1$.

\ref*{N1} The sequence is strictly increasing with $\varphi_0=0$ and $\varphi_k\le 3k/2$. Hence $35\varphi_k+4\le
52.5k+4<55k=A$, because $2.5k\ge5>4$.

\ref*{N2} The number $2\varphi_{i+1}-\varphi_i$ equals $3q+2$ if $i=2q$ and $3q+5$ if $i=2q+1$.

\ref*{N3} Integrality is clear. By \ref*{N1}, $0\le5\varphi_j<A/7$ for all $j\le k$, which gives the ranges for
singles and triples. For the big jobs note that $\Phi_i\le7\varphi_k$, so $0\le5\Phi_i+e_i\le35\varphi_k+3\le A-2$
by \ref*{N1} and therefore $p(g_i)=(16-u_i)A-5\Phi_i-e_i$ lies in $[8A+2,\,9A]$ for $i<k$ and in
$[12A+2,\,13A]$ for $i=k$. So the ranges of the singles, the triples, the job $x$ and the big jobs are
pairwise disjoint, and $g_k$ differs from the other big jobs. Within a class the sizes are distinct: $\varphi_j$
and $\varphi_{i-1}+2\varphi_i$ are strictly increasing, and for $i+1<k$ we have $5(\Phi_{i+1}-\Phi_i)\ge35>e_i-e_{i+1}$,
so $5\Phi_i+e_i$ is strictly increasing on the inner levels.
\end{proof}

\paragraph{Two assignments.} Table~\ref{tab:assign} defines an assignment $S$ of $I$ and an assignment $S'$ of $I^+$; these
are the assignments of Figure~\ref{fig:k3}. Here and below, in an assignment in which every machine holds
exactly one big job, a machine that holds a job of type $g_i$ is called a \emph{level-$i$ machine}; there are
$2^{i-1}$ machines of level $i$. The machines of level $k$ are the leaves, the others are inner machines.

\begin{table}[ht]
\centering
\begin{tabular}{llllll}
\toprule
level & machines & jobs in $S$ & load & jobs in $S'$ & load\\
\midrule
$1$ & $1$ & $g_1,\ a_0,\ 2{\times}b_2$ & $T-1$ & $g_1,\ x,\ a_0,\ 2{\times}a_1,\ 4{\times}a_2$ & $T+1$\\
$1<i<k$ & $2^{i-1}$ & $g_i,\ a_{i-1},\ 2{\times}b_{i+1}$ & $T$ & $g_i,\ b_i,\ 4{\times}a_{i+1}$ & $T-1$\\
$k$ & $2^{k-1}$ & $g_k,\ a_{k-1},\ 2{\times}a_k$ & $T$ & $g_k,\ b_k$ & $T+1$\\
\bottomrule
\end{tabular}
\caption{The assignments $S$ (of $I$) and $S'$ (of $I^+$). Here ``$2{\times}b_2$'' stands for two jobs of type $b_2$,
and so on.}
\label{tab:assign}
\end{table}

\begin{lemma}[Reference assignments]\label{lem:ref}
\leavevmode
\begin{enumerate}[label=\textup{(\alph*)}]
\item $S$ assigns every job of $I$ exactly once, and $S'$ assigns every job of $I^+$ exactly once.
\item In $S$ and in $S'$, the light jobs on a level-$i$ machine have exactly $u_i$ units and total offset
  $\Phi_i$.
\item The light jobs of $I$ have $\sum_{i=1}^k2^{i-1}u_i$ units and total offset $\sum_{i=1}^k2^{i-1}\Phi_i$; the same holds for
  $I^+$. The loads are as stated in Table~\ref{tab:assign}; in particular $p(I)=mT-1$ and $p(I^+)=mT+3$.
\end{enumerate}
\end{lemma}

\begin{proof}
(a) In $S$, the single $a_j$ with $j\le k-2$ occurs once on each of the $2^j$ machines of level $j+1$,
and on the $2^{k-1}$ leaves there are $2^{k-1}$ copies of $a_{k-1}$ and $2^k$ copies of $a_k$. The triple $b_i$ occurs
twice on each of the $2^{i-2}$ machines of level $i-1$. In $S'$, the root holds all copies of $a_0,a_1,a_2$
and the job $x$; the single $a_j$ with $3\le j\le k$ occurs four times on each of the $2^{j-2}$ machines of
level $j-1$; and $b_i$ occurs once on each of the $2^{i-1}$ machines of level $i$. Both assignments use one $g_i$ on each of the $2^{i-1}$ machines of level $i$, exhausting precisely the available copies.

(b) In $S$, an inner machine of level $i$ carries $1+3+3=7$ units with offset $\varphi_{i-1}+2(\varphi_i+2\varphi_{i+1})=
\Phi_i$, and a leaf carries three singles with offset $\varphi_{k-1}+2\varphi_k=\Phi_k$. In $S'$, the root carries seven
singles with offset $\varphi_0+2\varphi_1+4\varphi_2=\Phi_1$ (the job $x$ has no units and no offset), an inner machine
of level $i\ge2$ carries $3+4=7$ units with offset $(\varphi_{i-1}+2\varphi_i)+4\varphi_{i+1}=\Phi_i$, and a leaf carries
the triple $b_k$ with three units and offset $\varphi_{k-1}+2\varphi_k=\Phi_k$.

(c) The first statement follows from (a) and (b). By~\eqref{eq:size}, a level-$i$ machine whose light jobs
have $u_i$ units, offset $\Phi_i$ and extra $c$ has load $(T-u_iA-5\Phi_i-e_i)+u_iA+5\Phi_i+c=T-e_i+c$.
In $S$ the extra is $2$ on the inner machines and $0$ on the leaves; in $S'$ it is $4$ on the root and $1$ on
all other machines. This gives the loads in the table, and summing them yields $p(I)=mT-1$
and $p(I^+)=(T+1)+(2^{k-1}-2)(T-1)+2^{k-1}(T+1)=mT+3$.
\end{proof}

Figure~\ref{fig:budgets} summarizes how the units of a machine are grouped into jobs in $S$ and in $S'$, and
how the budgets are used.

% ==================================================================
\section{Assignments with small makespan}

\begin{lemma}[Normal form]\label{lem:normal}
Let $\delta\in\{0,1\}$ and let $\sigma$ be an assignment of $I$ or of $I^+$ with makespan
at most $T+\delta$. Then:
\begin{enumerate}[label=\textup{(\roman*)}]
\item every machine holds exactly one big job;
\item on every level-$i$ machine the light jobs have exactly $u_i$ units;
\item on every level-$i$ machine the light jobs have total offset exactly $\Phi_i$ and total extra at most
  $e_i+\delta$.
\end{enumerate}
\end{lemma}

\begin{proof}
(i) By \ref*{N3}, two big jobs have total size at least $16A+4>T+1$. As there are $m$ big
jobs and $m$ machines, every machine holds exactly one.

(ii) Let $L$ be the set of light jobs on a level-$i$ machine. Then
\[
  p(L)\le T+\delta-p(g_i)=u_iA+5\Phi_i+e_i+\delta\le u_iA+35\varphi_k+4<(u_i+1)A
\]
by \ref*{N1}. Since $p(L)\ge\units(L)\cdot A$ by~\eqref{eq:size}, we get $\units(L)\le u_i$. By (i) there are $2^{i-1}$ machines
of level $i$, and by Lemma~\ref{lem:ref}(c) the light jobs have $\sum_i2^{i-1}u_i$ units in total. Hence $\units(L)=u_i$
on every machine.

(iii) By (ii) and~\eqref{eq:size}, $u_iA+5\off(L)+\ext(L)=p(L)\le u_iA+5\Phi_i+e_i+\delta$, that is,
\begin{equation}\label{eq:offext}
  5\off(L)+\ext(L)\le5\Phi_i+e_i+\delta.
\end{equation}
As $e_i+\delta\le4$, this gives $5\off(L)\le5\Phi_i+4$ and hence $\off(L)\le\Phi_i$. The total offset of all light jobs
is $\sum_i2^{i-1}\Phi_i$ (Lemma~\ref{lem:ref}(c)), so $\off(L)=\Phi_i$ on every machine, and~\eqref{eq:offext} gives $\ext(L)\le e_i+\delta$.
\end{proof}

\begin{lemma}[Before the arrival]\label{lem:before}
$\OPT(I)=T$. Moreover, in every assignment of $I$ with
makespan at most $T$, every inner machine of level $i$ holds, besides $g_i$, exactly one single $a_{i-1}$
and two triples $b_{i+1}$, and every leaf holds, besides $g_k$, exactly one single $a_{k-1}$ and two singles
$a_k$.
\end{lemma}

\begin{proof}
Since $p(I)=mT-1>m(T-1)$ and all sizes are integers, every assignment has makespan
at least $T$; the assignment $S$ has makespan $T$. Now let $\sigma$ be an assignment of $I$ with makespan
at most $T$ and apply Lemma~\ref{lem:normal} with $\delta=0$.

\emph{Triples.} A leaf has total extra at most $e_k=0$, so it holds no triple. Hence the $\sum_{i=2}^k2^{i-1}=
2^k-2$ triples are assigned to the $2^{k-1}-1$ inner machines. An inner machine carries only seven
units and therefore at most two triples. Consequently every inner machine holds exactly two
triples, and one single for the seventh unit.

\emph{Inner machines.} We show by induction on $i=1,\dots,k-1$ that every level-$i$ machine holds
$a_{i-1}$ and two copies of $b_{i+1}$. Assume this for the levels $1,\dots,i-1$. Then all copies of $a_0,\dots,a_{i-2}$
and of $b_2,\dots,b_i$ are on the levels $1,\dots,i-1$. So a level-$i$ machine holds a single $a_j$ with $j\ge i-1$
and triples $b_l,b_{l'}$ with $l,l'\ge i+1$, and by \ref*{N1} its offset is
\[
  \varphi_j+(\varphi_{l-1}+2\varphi_l)+(\varphi_{l'-1}+2\varphi_{l'})\;\ge\;\varphi_{i-1}+2(\varphi_i+2\varphi_{i+1})=\Phi_i,
\]
with equality only if $j=i-1$ and $l=l'=i+1$. By Lemma~\ref{lem:normal}(iii) equality holds.

\emph{Leaves.} By the above, the jobs on the leaves are the $2^{k-1}$ copies of $a_{k-1}$ and the $2^k$ copies
of $a_k$, three singles on each leaf. A leaf with $n$ copies of $a_{k-1}$ has offset $n\varphi_{k-1}+(3-n)\varphi_k$, and
this equals $\Phi_k=\varphi_{k-1}+2\varphi_k$ only for $n=1$.
\end{proof}

\begin{lemma}[After the arrival]\label{lem:after}
$\OPT(I^+)=T+1$. Moreover, in every assignment of $I^+$ with
makespan at most $T+1$, the root holds, besides $g_1$, exactly the job $x$, the single $a_0$, two singles
$a_1$ and four singles $a_2$; every inner machine of level $i\ge2$ holds, besides $g_i$, exactly one triple $b_i$
and four singles $a_{i+1}$; and every leaf holds, besides $g_k$, exactly one triple $b_k$.
\end{lemma}

\begin{proof}
Since $p(I^+)=mT+3>mT$, every assignment has makespan at least $T+1$; the
assignment $S'$ has makespan $T+1$. Now let $\sigma'$ be an assignment of $I^+$ with makespan at most
$T+1$ and apply Lemma~\ref{lem:normal} with $\delta=1$.

\emph{The root.} The job $x$ has extra $4$, and $e_i+1\ge4$ holds only for $i=1$. So $x$ is on the root,
and since $e_1+1=4$ the root holds no triple. Its seven units are therefore seven singles, and
their offsets sum to $\Phi_1=\varphi_0+2\varphi_1+4\varphi_2$. By \ref*{N1}, the seven singles with the smallest offsets
are $a_0$, the two copies of $a_1$ and the four copies of $a_2$; their offsets sum to exactly $\Phi_1$, and every
other choice of seven singles has a larger sum. So the root holds $x,a_0,2{\times}a_1,4{\times}a_2$.

\emph{Inner machines of level $i\ge2$.} We show by induction on $i=2,\dots,k-1$ that every level-$i$
machine holds $b_i$ and four copies of $a_{i+1}$. Assume this for the levels $2,\dots,i-1$. Together with
the statement for the root, the jobs not assigned to the levels $1,\dots,i-1$ are exactly the triples
$b_i,\dots,b_k$ and the singles $a_{i+1},\dots,a_k$. View a triple $b_l$ as three units with offsets $\varphi_{l-1},\varphi_l,\varphi_l$.
The units of the remaining jobs then have the following offsets.
\begin{center}
\begin{tabular}{ll}
\toprule
remaining job & offsets of its units\\
\midrule
$b_i$ & $\varphi_{i-1},\ \varphi_i,\ \varphi_i$\\
$b_{i+1}$ & $\varphi_i,\ \varphi_{i+1},\ \varphi_{i+1}$\\
$a_{i+1}$ & $\varphi_{i+1}$\\
$a_l$ and $b_l$ with $l\ge i+2$ & all at least $\varphi_{i+1}$\\
\bottomrule
\end{tabular}
\end{center}

Consider a level-$i$ machine that holds no copy of $b_i$. It holds at most two triples, hence
at most two units of offset less than $\varphi_{i+1}$, and these have offset $\varphi_i$. So its offset is at least
$2\varphi_i+5\varphi_{i+1}>\varphi_{i-1}+2\varphi_i+4\varphi_{i+1}=\Phi_i$, contradicting Lemma~\ref{lem:normal}(iii). Hence every level-$i$
machine holds a copy of $b_i$; as there are $2^{i-1}$ copies and $2^{i-1}$ machines of level $i$, every level-$i$
machine holds exactly one.

Let $M$ be a level-$i$ machine. Besides $b_i$ it holds four units, with total offset $\Phi_i-(\varphi_{i-1}+2\varphi_i)=
4\varphi_{i+1}$, coming from singles $a_{l'}$ with $l'\ge i+1$ and triples $b_l$ with $l\ge i+1$. If these are four
singles, each has offset at least $\varphi_{i+1}$, so all four are copies of $a_{i+1}$. Otherwise they are one triple
$b_l$ and one single $a_{l'}$. If $l\ge i+2$, their offset is at least $\varphi_{i+1}+2\varphi_{i+2}+\varphi_{i+1}>4\varphi_{i+1}$, which is
impossible. If $l=i+1$, then $\varphi_i+2\varphi_{i+1}+\varphi_{l'}=4\varphi_{i+1}$, that is, $\varphi_{l'}=2\varphi_{i+1}-\varphi_i$, contradicting
\ref*{N2}. So $M$ holds $b_i$ and $4{\times}a_{i+1}$.

\emph{Leaves.} By the above, the only jobs that are not on inner machines are the $2^{k-1}$ copies of
$b_k$. Each of the $2^{k-1}$ leaves carries three units, hence exactly one of them.
\end{proof}

\begin{lemma}[Distance]\label{lem:dist}
Let $\sigma$ be an assignment of $I$ with makespan at most $T$ and let $\sigma'$ be an
assignment of $I^+$ with makespan at most $T+1$, on the same $m$ machines. For a machine $M$
let $R_M$ be the set of jobs $j\in I$ with $\sigma(j)=M\ne\sigma'(j)$. Then $p(R_M)\ge3A$ for every machine
$M$. Consequently the jobs $j\in I$ with $\sigma'(j)\ne\sigma(j)$ have total size at least $3Am$.
\end{lemma}

\begin{proof}
By Lemmas~\ref{lem:before} and~\ref{lem:after}, the jobs on each machine are given by the rows of Table~\ref{tab:assign}. Let $i$
be the level of $M$ under $\sigma$. If the big job that $\sigma$ assigns to $M$ belongs to $R_M$, then $p(R_M)\ge8A$ by
\ref*{N3}. Otherwise $M$ still holds this job under $\sigma'$ and hence is a level-$i$ machine under $\sigma'$ as well.
Then every job on $M$ under $\sigma$ whose type does not occur in the row of $S'$ for level $i$ belongs
to $R_M$. For $i=1<k$ these are the two triples $b_2$; for $1<i<k$ these are the single $a_{i-1}$ and
the two triples $b_{i+1}$; for $i=k$ these are the single $a_{k-1}$ and the two singles $a_k$. In each case
$p(R_M)\ge3A$ by \ref*{N3}. The sets $R_M$ are pairwise disjoint, which gives the second statement.
\end{proof}

\begin{proof}[Proof of Theorem~\ref{thm:offline}]
The sizes of the jobs in $I$ lie between $A=55k$ and $13A=715k$ by \ref*{N3}.
Part (a) is Lemma~\ref{lem:before} together with the loads of $S$ in Table~\ref{tab:assign}, part (b) is Lemma~\ref{lem:after}, and part
(c) is Lemma~\ref{lem:dist} with $3A=165k$. For (a) and (b) we use that jobs of equal size have the same
type.
\end{proof}

% ==================================================================
\section{Proof of the lower bound}

\begin{proof}[Proof of Theorem~\ref{thm:main}]
Consider a deterministic online algorithm that is $(1+\eps)$-competitive and
has migration factor $\beta$, and run it on $m=2^k-1$ machines. The jobs of $I$ are presented in an
arbitrary order, followed by the job $x$. All sizes are integers, so all loads are integers.

Let $\sigma$ be the assignment of the algorithm after the last job of $I$. Its makespan is at most
$(1+\eps)\OPT(I)=(1+\eps)T<T+1$, because $\eps T<1$; hence it is at most $T$. Let $\sigma'$ be the
assignment after the arrival of $x$. Its makespan is at most $(1+\eps)\OPT(I^+)=(1+\eps)(T+1)<
T+2$, because $\eps(T+1)<1$; hence it is at most $T+1$.

By Lemma~\ref{lem:dist}, the jobs migrated at the arrival of $x$ have total size at least $3Am$. By the
definition of the migration factor this is at most $\beta\,p_x=4\beta$. Therefore
\[
  \beta\;\ge\;\tfrac34Am=\tfrac{165}{4}\,k\,(2^k-1),
\]
and the right-hand side exceeds $2^k$ because $2^k-1\ge2^{k-1}$.
\end{proof}

\begin{proof}[Proof of Corollary~\ref{cor:main}]
Let $k$ be the largest integer with $880k+1<1/\eps$. Since $1/\eps\ge1762>
880\cdot2+1$, we have $k\ge2$. By the maximality of $k$, $880(k+1)+1\ge1/\eps$, hence $k\ge\frac{1}{880\eps}-\frac{1}{880}-1>
\frac{1}{880\eps}-2$. A $(1+\eps)$-competitive algorithm is in particular $(1+\eps)$-competitive on inputs with
$2^k-1$ machines, so Theorem~\ref{thm:main} shows that its migration factor exceeds $2^k>2^{1/(880\eps)-2}$.
\end{proof}

% ==================================================================
% ==================================================================
\bibliographystyle{plain}
\bibliography{bib}

\appendix
\section{The instance for \texorpdfstring{$k=3$}{k=3}}\label{app:k3}

For $k=3$ we have $m=7$, $A=165$, $T=2640$, $(\varphi_0,\dots,\varphi_3)=(0,1,3,4)$, $(u_1,u_2,u_3)=(7,7,3)$,
$(\Phi_1,\Phi_2,\Phi_3)=(14,23,11)$ and $(e_1,e_2,e_3)=(3,2,0)$. The jobs and the two assignments of
Figure~\ref{fig:k3} are listed in Tables~\ref{tab:k3jobs} and~\ref{tab:k3assign}. For example, the triple $b_3$ has the digits $(3,11,1)$ and the
size $3\cdot165+5\cdot11+1=551$, and the big job $g_2$ has size $2640-(7\cdot165+5\cdot23+2)=1368$.
Here $p(I)=18479=7\cdot2640-1$ and $p(I^+)=18483=7\cdot2640+3$.

Lemma~\ref{lem:dist} guarantees that jobs of total size at least $3Am=3465$ are migrated. If the big
jobs stay in place, the migrated jobs are all light jobs except $a_0$, of total size $2\cdot531+2\,(170+2\cdot
551)+4\,(180+2\cdot185)=5806$, and this is the minimum over all ways of matching the machines
of $S$ with those of $S'$: a machine whose big job moves loses at least $1368$, which is more
than the at most $1272$ that any machine loses when the big jobs stay in place. Thus every algorithm that is $(1+\eps)$-competitive for some $\eps<1/2641$
has migration factor at least $5806/4>1451$ on seven machines.

\begin{table}[ht]
\centering
\begin{tabular}{lcccccccccc}
\toprule
type & $a_0$ & $a_1$ & $a_2$ & $a_3$ & $b_2$ & $b_3$ & $g_1$ & $g_2$ & $g_3$ & $x$\\
\midrule
size & 165 & 170 & 180 & 185 & 531 & 551 & 1412 & 1368 & 2090 & 4\\
copies & 1 & 2 & 4 & 8 & 2 & 4 & 1 & 2 & 4 & 1\\
units & 1 & 1 & 1 & 1 & 3 & 3 & -- & -- & -- & 0\\
offset & 0 & 1 & 3 & 4 & 7 & 11 & -- & -- & -- & 0\\
extra & 0 & 0 & 0 & 0 & 1 & 1 & -- & -- & -- & 4\\
\bottomrule
\end{tabular}
\caption{The jobs for $k=3$.}
\label{tab:k3jobs}
\end{table}

\begin{table}[ht]
\centering
\begin{tabular}{lllllll}
\toprule
level & machines & job sizes in $S$ & load & job sizes in $S'$ & load\\
\midrule
1 & 1 & 1412, 165, 2$\times$531 & 2639 & 1412, 4, 165, 2$\times$170, 4$\times$180 & 2641\\
2 & 2 & 1368, 170, 2$\times$551 & 2640 & 1368, 531, 4$\times$185 & 2639\\
3 & 4 & 2090, 180, 2$\times$185 & 2640 & 2090, 551 & 2641\\
\bottomrule
\end{tabular}
\caption{The assignments $S$ and $S'$ for $k=3$.}
\label{tab:k3assign}
\end{table}

% ==================================================================

\end{document}